\RequirePackage{fix-cm}
\let\manuscriptKernelLabel\label
\documentclass[prb,twocolumn,a4paper,floatfix]{revtex4}
\ifdefined\IfFormatAtLeastTF
  \IfFormatAtLeastTF{2023-06-01}{\let\label\manuscriptKernelLabel}{}
\fi
\ifdefined\pdfsuppresswarningpagegroup\pdfsuppresswarningpagegroup=1\fi
\usepackage[utf8]{inputenc}
\usepackage[T1]{fontenc}
\usepackage{lmodern}
\usepackage{array}[=2016-10-06]
\usepackage{amsmath,amssymb,bm,graphicx}
\usepackage{microtype}
\usepackage{hyperref}
\usepackage[all]{hypcap}
\hypersetup{
  hidelinks,
  pdftitle={Emergence of gapped spin liquid phase in the spin-1/2 J1-J2-J3 Heisenberg model on the square lattice: a bosonic RVB theory},
  pdfauthor={Ke-Wei Huang and Tao Li},
  pdfdisplaydoctitle=true
}

\newcounter{panel}[figure]
\renewcommand{\thepanel}{\alph{panel}}

\newcommand{\panelhead}[2]{%
  \par\noindent\makebox[\linewidth][l]{\refstepcounter{panel}%
  \label{pan:#1}\small\bfseries(\thepanel)\normalfont\small\hspace{.65em}#2}\par\nobreak
  \vspace{3pt}}
\newcommand{\panelref}[2]{\hyperref[pan:#2]{\ref*{fig:#1}(\ref*{pan:#2})}}
\DeclareRobustCommand{\panletter}[1]{\hyperref[pan:#1]{(\ref*{pan:#1})}}

\begin{document}
\bibpunct{[}{]}{,}{n}{}{,}
\makeatletter
\ifdefined\place@bibnumber@inl
  \let\place@bibnumber\place@bibnumber@inl
\fi
\makeatother
\renewcommand{\bibfont}{\fontsize{9.0}{10.7}\selectfont\interlinepenalty=10000\relax\rightskip=0pt plus 2.2em\relax}
\hyphenation{Gutz-wil-ler}

\title{Emergence of gapped spin liquid phase in the spin-$\frac{1}{2}$ $J_1-J_2-J_3$ Heisenberg model on the square lattice: a bosonic RVB theory}
\author{Ke-Wei Huang and Tao Li}
\email{litao_phys@ruc.edu.cn}
\affiliation{School  of Physics, Renmin University of China, Beijing 100872, P.R. China}

\begin{abstract}
We investigate the ground-state phase diagram of the spin-$\frac{1}{2}$ $J_1$--$J_2$--$J_3$ Heisenberg model on
the square lattice within the framework of bosonic resonating valence bond (RVB) theory. Guided by a semiclassical analysis
of the model, we develop a systematic approach to constructing Schwinger boson mean-field ans\"atze for the competing quantum
phases. The resulting mean-field phase diagram features an extended region of a gapped spin liquid that emerges continuously from the
collinear N\'eel-ordered phase. We assess the effects of Gutzwiller projection using both a cluster approximation
developed in this work and variational Monte Carlo simulations of fully projected RVB states on finite lattices. Remarkably,
the spin liquid region survives Gutzwiller projection and extends to $J_2=0$, despite the enhanced tendency toward valence-bond crystal order
revealed by our unrestricted optimization of the RVB amplitudes. We further argue that the spin liquid can be locally stable
against Gaussian gauge fluctuations despite the staggered $U(1)$ gauge symmetry of the underlying mean-field ansatz.
Central to this argument is the exact enforcement of the local single-occupancy constraint in deriving the low-energy
effective action for the emergent gauge field. Our results suggest that a fully symmetric gapped $Z_2$ spin liquid can
emerge continuously from a collinear N\'eel-ordered phase.
\end{abstract}

\maketitle

\section{Introduction}
Quantum spin liquids are exotic states of matter that may exhibit nontrivial ground state topology and support fractionalized excitations~\cite{balents,lhuillier}. The resonating valence bond (RVB) picture proposed by Anderson more than half a century ago~\cite{RVB} remains one of the most intuitive ways to understand the intricate pattern of quantum entanglement of these states.  An RVB state is a coherent superposition of different singlet pairing configurations of the local spins on the lattice. The short-range RVB state~\cite{rk1988}, which can exhibit $Z_2$ topological order~\cite{wen1991,ms2001,msf2001}, was among the earliest proposals for a quantum spin liquid. The presence of a finite bulk gap also renders such a spin liquid robust against weak local perturbations. Despite its apparent simplicity, however, realizing a gapped $Z_2$ spin liquid in microscopic models and real materials remain a major challenge in the field of
quantum magnetism.

Geometric frustration provides one of the most promising routes to realizing quantum spin liquids. Numerical studies of frustrated quantum antiferromagnets with Heisenberg-type exchange interactions have, however, yielded conflicting evidence for the existence of gapped $Z_2$ spin liquids. For example, density matrix renormalization group (DMRG)
studies have reported evidence for a gapped $Z_2$ spin liquid ground state in both the spin-$\frac{1}{2}$ nearest-neighbor Heisenberg antiferromagnet on the kagome lattice~\cite{white,depen} and the spin-$\frac{1}{2}$ $J_1$--$J_2$ Heisenberg model on the square lattice in the strongly frustrated regime near $J_2/J_1=1/2$~\cite{jiang}. In both cases, the smallness of
the reported excitation gaps, particularly in the spin-singlet channel, makes it difficult to establish whether they remain finite in the thermodynamic limit. Both claims have been challenged by other studies reporting evidence for gapless behavior in the same parameter regimes~\cite{liao,nomura}.

In particular, gapless spin liquids with Dirac-like spinon dispersions have been proposed for the spin-$\frac{1}{2}$ $J_1$--$J_2$ Heisenberg model on the kagome~\cite{hastings,ran}, square, and triangular lattices~\cite{yunoki} in the strongly frustrated regimes near $J_2/J_1=0$, $1/2$~\cite{nomura,Jin2025}, and $1/8$~\cite{triangular,Hu2019DSL}, respectively within the fermionic RVB theory.  These observations raise an intriguing question. Why do frustrated Heisenberg antiferromagnets appear to favor either gapless spin liquids, particularly those with Dirac-like spinon dispersions, or gapped spin liquids with excitation gaps much smaller than the dominant exchange scale? 
 
A natural answer to the above question is that all these reported spin liquid candidate emerge in close proximity to magnetically ordered phases, which host gapless transverse Goldstone modes as a consequence of spontaneous spin-rotation symmetry breaking.  Assuming that the transition to the neighboring magnetically ordered phase is continuous, we expect the spin liquid to inherit the characteristic spin correlation pattern of the ordered phase over distances shorter than the spin correlation length. As the phase boundary is approached from the spin liquid side, the spin correlation length should diverge and the spin gap should vanish.

Describing such a spin liquid poses a particular challenge for fermionic RVB theory. The Pauli exclusion principle precludes the condensation of individual fermionic spinons and, together with Wick's theorem, imposes a stringent bound on the total strength of spin correlations in a spin-rotation-invariant fermionic Gaussian state. The stronger the short-range spin correlations, the less weight remains available for correlations at larger distances.  As in itinerant magnetism, long-range spin correlations can be enhanced within the random phase approximation (RPA). Such corrections, however, leave the underlying Gaussian variational state subject to the same constraint. Within this itinerant picture, the development of magnetic long-range order ultimately requires the spontaneous breaking of spin-rotation symmetry through the emergence of a nonzero order parameter in the spin channel.

In this light, a Dirac-like spinon dispersion may represent a particularly favorable compromise between accommodating long-range spin correlations and preserving the short-range correlations favored by the microscopic exchange interactions. The apparent preference for a gapless Dirac spin liquid in fermionic RVB studies may therefore reflect, at least in part,
the limitations of the variational ans\"atze themselves. This raises the question of how faithfully fermionic RVB theory can describe a spin liquid in the immediate vicinity of a magnetic ordering instability, a situation frequently encountered in both theoretical and experimental searches for quantum spin liquids. The viability of such Dirac spin liquids on the square lattice has recently been called into question by an argument based on reflection positivity.

These considerations motivate our use of bosonic RVB theory to describe a gapped spin liquid in the vicinity of a magnetic ordering transition~\cite{liang,sandvik,boson}. A key advantage of this approach is that it treats the gapped spin liquid and the magnetically ordered phase on an equal footing. Magnetic order arises naturally through the condensation of bosonic spinons~\cite{schwinger,auerbach}. Moreover, the absence of a Pauli constraint on the occupation of individual spinon modes allows long-range spin correlations to build up without necessarily compromising the short-range correlations. Equivalently, the opening of a spinon gap in bosonic RVB theory affects spin correlations primarily at distances comparable to or larger than the spin correlation length. When the latter greatly exceeds the lattice spacing, the short-range spin correlations can remain nearly unchanged across the transition, as one would expect for a spin liquid emerging continuously from a magnetically ordered phase~\cite{liang}. 

Despite these advantages, bosonic RVB theory has its own limitations. First, bosonic RVB states are considerably more demanding to simulate than their fermionic counterparts. In the Ising basis, the wave function amplitude of a bosonic RVB state is given by a matrix permanent~\cite{tayMotrunich2011}, in contrast to the matrix determinant encountered in fermionic RVB theory.
While a determinant can be evaluated in polynomial time, the computational cost of evaluating a permanent exactly generally grows exponentially with system size. For unfrustrated systems, this difficulty can be circumvented by employing the loop gas algorithm~\cite{liang} in the valence bond basis. In frustrated systems, however, the applicability of this algorithm is severely limited by the negative sign problem. Consequently, most previous studies of frustrated quantum antiferromagnets within bosonic RVB theory have been restricted to the mean-field level, namely, Schwinger boson mean-field theory (SBMFT)~\cite{schwinger,auerbach}, in which the local single-occupancy constraint is enforced only on average.

Relaxing the local occupancy constraint, however, can have far-reaching consequences. The resulting lack of boson rigidity can lead to a substantial underestimate of the effects of quantum fluctuations and, consequently, an overestimate of the tendency toward spinon condensation and magnetic ordering. SBMFT may thus fail to capture even the qualitative features of the spin correlations in the true ground state. Indeed, in many frustrated quantum antiferromagnets, a spin liquid phase emerges within SBMFT only when the spin length is artificially reduced below its physical value of $S=1/2$~\cite{wangf,Bauer2017}. In a recent work~\cite{Huang2026}, we have also shown that relaxing the local occupancy constraint can lead to qualitatively
incorrect predictions for the ground state structure and spin dynamics of quantum antiferromagnets.   

A widely adopted approach to going beyond SBMFT is to interpret the mean-field solution as a saddle point of the Euclidean action in the path-integral formulation of the problem~\cite{schwinger}. A Gaussian expansion about the saddle point then yields a low-energy effective theory, which generally takes the form of a gauge theory owing to the intrinsic gauge
redundancy of the Schwinger boson representation of the spin operator. It is hoped that accounting for gauge fluctuations about the saddle point can at least partially remedy the deficiencies of SBMFT~\cite{ghioldi}. One particularly important implication of this conventional effective gauge theory is that a fully symmetric gapped spin liquid cannot emerge continuously from a collinear N\'eel-ordered phase. This conclusion follows from the residual staggered $U(1)$ gauge symmetry of the saddle-point action and the associated instanton effects~\cite{read,read1,read2}. More specifically, once the bosonic spinons become fully gapped, instantons of the compact $U(1)$ gauge field are expected to proliferate, leading to spinon confinement~\cite{polyakov}. For a spin-$\frac{1}{2}$ antiferromagnet on the square lattice, the nontrivial Berry phases associated with these instantons~\cite{haldane} further lead to spontaneous breaking of lattice translation symmetry and the development of valence-bond crystal (VBC) order~\cite{read,read1}. A direct continuous transition between the N\'eel-ordered and VBC phases~\cite{sandvik07} has nevertheless been
proposed within the scenario of deconfined quantum criticality, in which quadrupled instantons are dangerously irrelevant at the deconfined quantum critical point (DQCP)~\cite{senthil}. Thus, within this conventional picture, deconfinement can occur at an isolated quantum critical point, but a stable, fully symmetric gapped spin liquid phase remains precluded in the immediate vicinity of the collinear N\'eel-ordered phase.

We question, however, the validity of the conventional effective gauge theory argument outlined above. As argued by one of us nearly a decade ago~\cite{li2017,tri}, the Lagrange multiplier enforcing the local single-occupancy constraint, which transforms as the temporal component of the emergent gauge field, should not be treated at the Gaussian level.
There is no a priori reason to expect the path integral over such a local variable to be dominated by the vicinity of any particular saddle point. The chemical potential appearing in SBMFT is more appropriately understood as a variational parameter specifying the Gaussian ground state than as the saddle-point value of the Lagrange multiplier in the path-integral formulation. We argue that a proper derivation of the low-energy effective action requires integrating out the Lagrange multiplier exactly, thereby strictly enforcing the local single-occupancy constraint. Within this framework, the spectrum of gauge flux fluctuations can be fully gapped despite the residual staggered $U(1)$ gauge symmetry of the mean-field ansatz. A continuous transition between a collinear N\'eel-ordered phase and a fully symmetric gapped spin liquid is thus entirely consistent with the underlying gauge structure. We further conjecture that a direct continuous transition between the N\'eel-ordered and VBC phases, if it exists at all, requires additional fine-tuning of the microscopic parameters and is therefore nongeneric.

In this work, we focus on the spin-$\frac{1}{2}$ $J_1$--$J_2$--$J_3$ Heisenberg model on the square lattice and ask whether a gapped spin liquid can be stabilized by the additional frustration introduced by the third-neighbor exchange $J_3$. The closely related $J_1$--$J_2$ model has been extensively studied over the past three
decades~\cite{doucot,schulz,capriotti,darradi}. At the classical level, the ground state exhibits N\'eel order with ordering wave vector $\mathbf{q}=(\pi,\pi)$ for $J_2/J_1<1/2$. For $J_2/J_1>1/2$, fluctuations select the collinear stripe order with ordering wave vector $\mathbf{q}=(\pi,0)$ or $(0,\pi)$ from the classically degenerate ground-state manifold. For $S=1/2$, quantum fluctuations are generally believed to destroy magnetic long-range order in the intermediate regime $0.4\lesssim J_2/J_1\lesssim 0.6$~\cite{jiang,sheng,wangl,nomura}. The nature of the ground state in this regime remains highly controversial.

In a DMRG study, Jiang, Yao, and Balents~\cite{jiang} reported evidence for a gapped $Z_2$ spin liquid in the range $0.41\lesssim J_2/J_1\lesssim 0.62$, which appears to emerge continuously from the N\'eel-ordered phase. This conclusion was subsequently challenged by another DMRG study by Gong \textit{et al.}~\cite{sheng}, who found
that the N\'eel-ordered phase for $J_2/J_1\lesssim 0.44$ is separated from a plaquette VBC phase for $0.50\lesssim J_2/J_1\lesssim 0.61$ by a narrow nonmagnetic region consistent with either a gapless spin liquid or near-critical behavior. More recently, Liu \textit{et al.}~\cite{Liu2022DQCP,Liu2024J123} investigated the ground-state phase diagram of the full $J_1$--$J_2$--$J_3$ model using large-scale tensor network simulations. They found an extended spin liquid region between the N\'eel-ordered and VBC phases, with the latter exhibiting either plaquette or mixed columnar--plaquette order. Interestingly, the spin liquid was identified as gapless and was argued to be intimately related to the DQCP between the N\'eel-ordered and VBC phases. More specifically, it was proposed that, upon tuning the exchange couplings, the line of direct continuous transitions between the two ordered phases bifurcates into two distinct phase boundaries enclosing an extended region of gapless spin liquid.

We find such an interpretation rather unconvincing. Even in the extensively studied $J$--$Q$ model~\cite{sandvik07}, the very existence of a genuine DQCP remains controversial~\cite{TakahashiJQ,dqflow}, and its realization may require additional fine-tuning of the microscopic parameters. It is thus far from clear by what mechanism the critical behavior associated with a DQCP could persist over such an extended region of the phase diagram without fine-tuning. The mere fact that the spin liquid is sandwiched between the N\'eel-ordered and VBC phases hardly constitutes sufficient evidence for such an interpretation. In particular, no compelling evidence has been presented for an emergent symmetry relating the N\'eel and VBC order parameters throughout the proposed spin liquid phase. It is also totally unknown what renders the relevant perturbation that drives the system away from the DQCP irrelevant throughout the proposed broad critical phase.

In this work, we investigate the ground-state phase diagram of the spin-$\frac{1}{2}$ $J_1$--$J_2$--$J_3$ Heisenberg model on the square lattice using four different theoretical approaches, all of which can be understood from a common bosonic variational perspective. We begin with a semiclassical analysis of the model, in which the spinons are assumed to be fully condensed and the ground state is approximated by a direct product of local spin coherent states, thereby neglecting quantum entanglement altogether.The resulting classical spin configurations provide a systematic starting point for constructing Schwinger boson mean-field ans\"atze for the competing quantum phases.

The remaining three approaches incorporate quantum entanglement at different levels within the framework of bosonic RVB theory. In SBMFT, the ground state is approximated by a Gaussian state of Schwinger bosons, with the local single-occupancy constraint enforced only on average. We subsequently investigate the effects of Gutzwiller projection, either approximately within a finite cluster or exactly over the entire lattice. To this end, we develop a cluster approximation to Gutzwiller projection based on the Gaussian form of the
reduced density matrix, together with a variational Monte Carlo algorithm for the unrestricted optimization of the RVB amplitudes in fully projected bosonic RVB states.

Despite substantial differences in their treatment of quantum entanglement, all four approaches reveal that the magnetic ordering patterns identified in the semiclassical limit remain central to understanding the overall structure of the quantum phase diagram. The most striking effect of quantum fluctuations is the emergence of an extended spin
liquid region adjacent to the N\'eel-ordered phase. This salient feature of the SBMFT phase diagram survives Gutzwiller projection. An important new feature revealed by full Gutzwiller
projection is the emergence of VBC order along a substantial portion of the phase boundary between the spin liquid and the diagonal spiral phase. The development of VBC order
reduces, but does not eliminate, the region of stability of the spin liquid. Although the fully projected calculations are subject to considerable finite-size effects in the strongly frustrated regime, the persistence of an extended spin liquid region adjacent to the N\'eel-ordered phase is a robust feature common to all three quantum treatments. This agreement lends support to the possibility that a fully symmetric spin liquid can emerge directly from a collinear N\'eel-ordered phase.

The remainder of this paper is organized as follows. In Sec.~\ref{sec:mean-field}, we formulate SBMFT as a variational theory and map out the mean-field phase diagram using semiclassically motivated ans\"atze. We examine the emergence of a gapped spin liquid from the N\'eel-ordered phase and its stability against Gaussian
gauge fluctuations. In Sec.~\ref{sec:Gutzwiller}, we investigate the effects of Gutzwiller projection using both a cluster approximation developed in this work and variational Monte Carlo simulations of fully projected bosonic RVB states. In Sec.~\ref{sec:comparison}, we compare the phase diagrams obtained at different levels of approximation and discuss the relative stability of the competing phases. Finally, in Sec.~\ref{sec:conclusion}, we summarize our findings, discuss their broader implications, and outline possible extensions of our approach to other frustrated quantum antiferromagnets.

\section{The model and its Schwinger Boson mean field phase diagram}\label{sec:mean-field} 
\subsection{Semiclassical phase diagram}\label{sec:classical}
The Hamiltonian of the model studied in this work has the form
\begin{equation}\label{eq:heisenberg}
H=\sum_{ i,j}J_{i,j}\mathbf{S}_{i}\cdot \mathbf{S}_{j},
\end{equation}
in which $\mathbf{S}_{i}$ denotes the $S=\frac{1}{2}$ quantum spin on site $i$ of the square lattice. $J_{i,j}$ denotes the the antiferromagnetic Heisenberg exchange coupling between site $i$ and $j$. We consider nearest-neighbor, next-nearest-neighbor, and third-nearest-neighbor exchange interactions, with coupling strengths \(J_1\), \(J_2\), and \(J_3\), respectively, all of which are assumed to be antiferromagnetic. 

To motivate the construction of the Schwinger boson mean-field ansätze, we first examine the semiclassical limit of the model. According to the Luttinger–Tisza criterion~\cite{luttinger,lyons}, a classical ground state of the model can be constructed in the form of a coplanar single-\(\mathbf{q}\) spiral, whose ordering wave vector is determined by minimizing the Fourier transform of the exchange couplings,
\begin{equation}\label{eq:exchange-fourier}
\begin{aligned}
J(\mathbf{q})={}&2J_1(\cos q_x+\cos q_y)\\
&+4J_2\cos q_x\cos q_y\\
&+2J_3(\cos 2q_x+\cos 2q_y).
\end{aligned}
\end{equation}
The minimization of \(J(\mathbf{q})\) [Eq.~\eqref{eq:exchange-fourier}] yields four distinct magnetically ordered phases, whose ordering wave vectors are summarized in Table~\ref{tab:classical}. The resulting classical phase diagram is shown in Fig.~\panelref{phase}{classical}. Both spiral phases reduce to the Néel-ordered phase in the commensurate limit \(q=\pi\), while the axial spiral phase also reduces to the stripe-ordered phase in the limit \(q=0\).
\begin{table}[!tp]
\caption{\label{tab:classical}
Ordering wave vectors of the four magnetically ordered
phases in the classical phase diagram of the square-lattice
$J_1-J_2-J_3$ Heisenberg model.
Symmetry-related wave vectors are implicit.
}
\centering
\renewcommand{\arraystretch}{1.6}
\begin{ruledtabular}
\begin{tabular}{ccc}
Magnetic order & $\mathbf{q}$ & $\cos q$ \\
\hline
N\'eel
& $(\pi,\pi)$
& --- \\

Stripe
& $(\pi,0)$, $(0,\pi)$
& --- \\

Axial spiral
& $(q,\pi)$, $(\pi,q)$
& $\displaystyle\frac{2J_2-J_1}{4J_3}$ \\[4pt]

Diagonal spiral
& $(q,q)$, $(q,-q)$
& $\displaystyle-\frac{J_1}{2J_2+4J_3}$ \\[4pt]
\end{tabular}
\end{ruledtabular}
\end{table}

\begin{figure*}[!tp]
\centering
\begin{minipage}[t]{.44\textwidth}
\panelhead{classical}{}
\includegraphics[width=\linewidth]{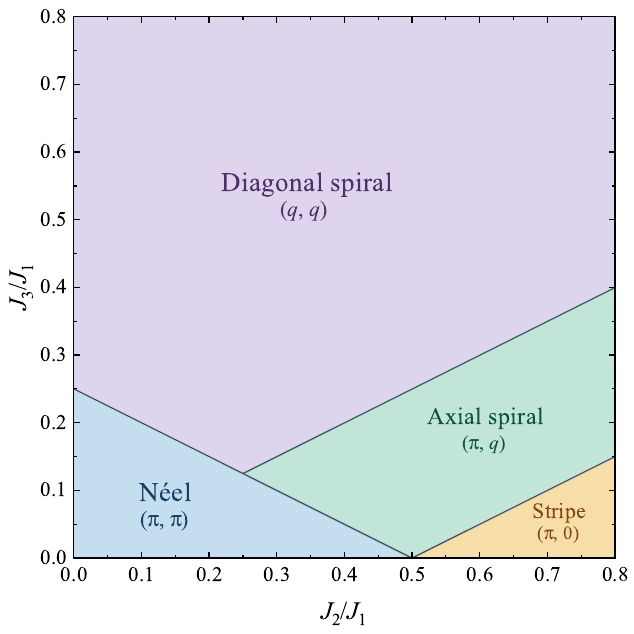}
\end{minipage}\hspace{.028\textwidth}%
\begin{minipage}[t]{.44\textwidth}
\panelhead{mean-field}{}
\includegraphics[width=\linewidth]{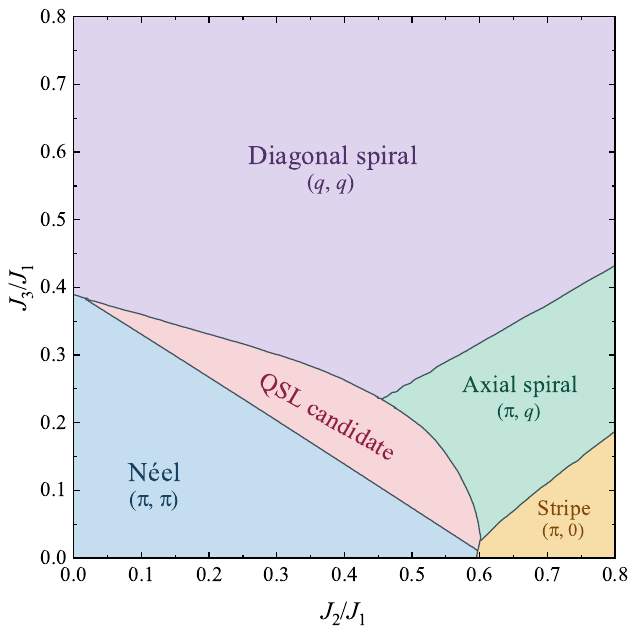}
\end{minipage}
\caption{
Comparison of \panletter{classical} the classical phase diagram and \panletter{mean-field} the phase diagram of the SBMFT.}
\label{fig:phase}
\end{figure*}
 
\subsection{Schwinger Boson mean field phase diagram}
The bosonic RVB theory starts from the Schwinger Boson representation of the spin operator~\cite{schwinger},
\begin{equation}\label{eq:schwinger}
\mathbf{S}_{i}=\frac{1}{2} \sum_{\alpha,\beta} b^{\dagger}_{i,\alpha} \bm{\sigma}_{\alpha,\beta} b_{i,\beta}.
\end{equation}
where \(\alpha,\beta=\pm 1\) denote the spin indices of the bosonic spinon operators, and \(\bm{\sigma}\) is the vector of Pauli matrices. To faithfully represent the physical spin-\(\frac{1}{2}\) Hilbert space, the bosonic spinon operators are subject to the local single-occupancy constraint
\begin{equation}\label{eq:constraint}
\sum_{\alpha}b^{\dagger}_{i,\alpha}b_{i,\alpha}=1
\end{equation}

Here we formulate SBMFT as a variational theory of the ground state, restricting the variational space to spin-rotation-invariant bosonic Gaussian states. We parametrize these states as the ground states of the following mean-field Hamiltonian
\begin{equation}\label{eq:mf-hamiltonian}
\begin{aligned}
H_{\mathrm{MF}}&=\sum_{i,j}(\mathcal{A}^{*}_{i,j}\hat{A}_{i,j}+\mathcal{A}_{i,j}\hat{A}^{\dagger}_{i,j})\\
&+\sum_{i,j}(\mathcal{B}^{*}_{i,j}\hat{B}_{i,j}+\mathcal{B}_{i,j}\hat{B}^{\dagger}_{i,j})\\
&+\lambda\sum_{i,\alpha}b^{\dagger}_{i,\alpha}b_{i,\alpha}
\end{aligned}
\end{equation}
where the bond operators
\begin{equation}\label{eq:singlet}
\begin{aligned}
\hat{A}_{i,j}&=(b_{i,\uparrow}b_{j,\downarrow}-b_{i,\downarrow}b_{j,\uparrow})\\
\hat{B}_{i,j}&=(b^{\dagger}_{i,\uparrow}b_{j,\uparrow}+b^{\dagger}_{i,\downarrow}b_{j,\downarrow})
\end{aligned}
\end{equation}
describe the singlet pairing and hopping of bosonic spinons on the lattice, respectively. This form of the mean-field Hamiltonian is motivated by the following operator identities in the physical spin Hilbert space
\begin{equation}\label{eq:exchange1}
\mathbf{S}_{i}\cdot \mathbf{S}_{j}=-\frac{1}{2}\hat{A}^{\dagger}_{i,j}\hat{A}_{i,j}+S^{2}=\frac{1}{2}:\hat{B}^{\dagger}_{i,j}\hat{B}_{i,j}:-S^{2}
\end{equation}
where the colons denote normal ordering. The two sets of complex bond parameters, \(\mathcal{A}_{i,j}\) and \(\mathcal{B}_{i,j}\), collectively define the mean-field ansatz and are treated as variational parameters specifying the Gaussian ground state of \(H_{\mathrm{MF}}\). Up to an overall normalization factor, this state takes the form of a coherent state of singlet spinon pairs,
\begin{equation}\label{eq:gaussian}
|\mathrm{G}\rangle=\mathcal{N}\exp \left( \sum_{i,j}a(i,j)\hat{A}^{\dagger}_{i,j}\right)|0\rangle
\end{equation}
where \(a(i,j)\) denotes the spinon pairing amplitude and \(|0\rangle\) is the spinon vacuum. The parameter \(\lambda\) plays the role of a negative chemical potential for the bosonic spinons and controls their average density. 

We emphasize that, as independent variational parameters, \(\mathcal{A}_{i,j}\) and \(\mathcal{B}_{i,j}\) may extend beyond third-neighbor bonds, even though the exchange interactions in the original Hamiltonian are restricted to the first three coordination shells. Moreover, they need not satisfy the self-consistency equations of conventional SBMFT. This variational formulation circumvents the Fierz ambiguity~\cite{Fierz1937} associated with the choice of relative weights assigned to different channels in a conventional multichannel mean-field decoupling~\cite{zhangSB}. We determine the optimal values of \(\mathcal{A}_{i,j}\) and \(\mathcal{B}_{i,j}\) by minimizing the expectation value of the original Hamiltonian in the Gaussian variational state,
\begin{equation}\label{eq:variational}
E[\{\mathcal{A}_{i,j}\}, \{\mathcal{B}_{i,j}\},\lambda]=\langle\mathrm{G}|H |\mathrm{G}\rangle
\end{equation} 
subject to the constraint that the total number of bosons equals the number of lattice sites \(N\) on average,
\begin{equation}\label{eq:mean-number}
N=\langle\mathrm{G}|\sum_{i} \hat{n}_{i} |\mathrm{G}\rangle
\end{equation} 
with $\hat{n}_{i}=\sum_{\alpha}b^{\dagger}_{i,\alpha}b_{i,\alpha}$ the local boson number.

To proceed, we need to specify the form of the mean-field ansatz. Here we restrict both \(\mathcal{A}_{i,j}\) and \(\mathcal{B}_{i,j}\) to bonds up to third neighbors and use the classical magnetic ordering patterns as a guide to their spatial structure. More specifically, in the semiclassical limit, the spin operators \(\mathbf{S}_i\) can be treated as classical vectors, and the Schwinger boson operators \(b_{i,\alpha}\) can be replaced by complex amplitudes describing the spinon condensate. The condensate spinor at each site is proportional to the wave function of a spin-\(\frac{1}{2}\) coherent state polarized along the local ordered moment and can thus be parametrized as
\begin{equation}\label{eq:coherent}
\begin{pmatrix}
b_{i,\uparrow}\\
b_{i,\downarrow}
\end{pmatrix}
=
\sqrt{2m}\,e^{i\varphi_i}
\begin{pmatrix}
\cos\frac{\theta_i}{2}\,e^{-i\phi_i/2}\\[4pt]
\sin\frac{\theta_i}{2}\,e^{i\phi_i/2}
\end{pmatrix},
\end{equation}
where \(\theta_i\) and \(\phi_i\) are the polar and azimuthal angles of the classical spin vector \(\mathbf{S}_i\), respectively, \(m\) is the magnitude of the ordered moment, and \(\varphi_i\) is an arbitrary local gauge phase. The freedom to choose \(\varphi_i\) can be exploited to simplify the form of the mean-field ansatz.

As discussed in Sec.~\ref{sec:classical}, each of the four classical phases admits a coplanar ground state characterized by a single ordering wave vector \(\mathbf{q}\). By virtue of the global spin-rotation symmetry of the model, we can choose the ordered moments to lie in the \(xz\) plane, with the spin at the origin pointing along the positive \(z\) axis. The four classical spin configurations can then be expressed in the unified form
\begin{equation}\label{eq:spin-order}
\mathbf{S}_i
=m\left(
\sin(\mathbf{q}\cdot\mathbf{r}_i),
0,
\cos(\mathbf{q}\cdot\mathbf{r}_i)
\right),
\end{equation}
where \(\mathbf{r}_i=(x_i,y_i)\) denotes the position of site \(i\) in units of the lattice constant, and \(\mathbf{q}\) takes the corresponding value specified in Sec.~\ref{sec:classical}. For the spin configuration in Eq.~\eqref{eq:spin-order}, we can choose the local gauge phases \(\varphi_i\) such that the spinon condensate is described by a real spinor of the particularly simple form
\begin{equation}\label{eq:real-spinor}
\begin{pmatrix}
b_{i,\uparrow}\\
b_{i,\downarrow}
\end{pmatrix}
=
\sqrt{2m}
\begin{pmatrix}
\displaystyle\cos\frac{\mathbf{q}\cdot\mathbf{r}_i}{2}\\[6pt]
\displaystyle\sin\frac{\mathbf{q}\cdot\mathbf{r}_i}{2}
\end{pmatrix}.
\end{equation}
Substituting these amplitudes into Eq.~\eqref{eq:singlet}, we obtain the following expressions for the singlet pairing and hopping amplitudes in the semiclassical limit,
\begin{equation}\label{eq:classical-bonds}
\begin{aligned}
A_{i,j}^{\mathrm{cl}}
&=2m\sin\frac{\mathbf{q}\cdot
(\mathbf{r}_j-\mathbf{r}_i)}{2},\\[6pt]
B_{i,j}^{\mathrm{cl}}
&=2m\cos\frac{\mathbf{q}\cdot
(\mathbf{r}_j-\mathbf{r}_i)}{2}.
\end{aligned}
\end{equation}
A particularly appealing feature of this gauge choice is that both amplitudes are real and translationally invariant, even when the underlying magnetic order is incommensurate.

As is evident from Eq.~\eqref{eq:classical-bonds}, for a given magnitude of the ordered moment, the classical pairing and hopping amplitudes are determined entirely by the relative orientations of the spins. In the quantum case, however, quantum fluctuations can renormalize these amplitudes to different extents on bonds of different lengths or orientations, even when their classical values coincide. It is thus natural to relax the quantitative relations between the bond amplitudes imposed by the classical spin configurations while retaining their characteristic symmetry properties. Guided by these considerations, we construct four families of mean-field ansätze, one for each of the four magnetically ordered phases in the classical phase diagram. Within each family, we retain the pattern of vanishing bond amplitudes and the relative signs between symmetry-related bonds inherited from the corresponding classical spin configuration. All remaining symmetry-inequivalent pairing and hopping amplitudes are treated as independent real variational parameters. The explicit forms of the four families of mean-field ansätze are summarized in Table~\ref{tab:ansatz}.

\begin{table*}[!tp]
\caption{\label{tab:ansatz}
Independent variational bond parameters up to the third neighbors of the four families of SBMFT ansatz motivated by the corresponding classical magnetic orders. The independent pairing and hopping parameters are denoted by $P$ and $F$, respectively. All variational parameters are real and can take either sign. }
\centering
\renewcommand{\arraystretch}{1.35}
\begin{ruledtabular}
\begin{tabular}{ccccc}
Bond parameter
& N\'eel
& Stripe
& Axial spiral
& Diagonal spiral \\
\hline
$\mathcal{A}_{i,i+x}$
& $P$ & $P_1$ & $P_{1x}$ & $P_1$ \\

$\mathcal{A}_{i,i+y}$
& $P$ & $0$ & $P_{1y}$ & $P_1$ \\

$\mathcal{A}_{i,i+x+y}$
& $0$ & $P_2$ & $P_2$ & $P_2$ \\

$\mathcal{A}_{i,i+x-y}$
& $0$ & $P_2$ & $-P_2$ & $0$ \\

$\mathcal{A}_{i,i+2x}$
& $0$ & $0$ & $P_{3x}$ & $P_3$ \\

$\mathcal{A}_{i,i+2y}$
& $0$ & $0$ & $0$ & $P_3$ \\
\hline
$\mathcal{B}_{i,i+x}$
& $0$ & $0$ & $F_{1x}$ & $F_1$ \\

$\mathcal{B}_{i,i+y}$
& $0$ & $F_1$ & $0$ & $F_1$ \\

$\mathcal{B}_{i,i+x+y}$
& $-F_2$ & $0$ & $-F_2$ & $F_{2+}$ \\

$\mathcal{B}_{i,i+x-y}$
& $F_2$ & $0$ & $F_2$ & $F_{2-}$ \\

$\mathcal{B}_{i,i+2x}$
& $-F_3$ & $-F_{3x}$ & $F_{3x}$ & $F_3$ \\

$\mathcal{B}_{i,i+2y}$
& $-F_3$ & $F_{3y}$ & $-F_{3y}$ & $F_3$ \\
\hline
Number of independent parameters
& $3$ & $5$ & $8$ & $7$ \\
\end{tabular}
\end{ruledtabular}
\end{table*}

For each of the four families of mean-field ansätze, we determine the optimal bond parameters by minimizing the expectation value of the original Heisenberg Hamiltonian [Eq.~\eqref{eq:heisenberg}] in the corresponding Gaussian ground state, subject to the average boson number constraint in Eq.~\eqref{eq:mean-number}. We then construct the variational mean-field phase diagram shown in Fig.~\panelref{phase}{mean-field} by comparing the minimum energies of the four families at each point in the parameter space and classifying the lowest-energy solution according to its symmetries and spinon condensation pattern.

The most striking prediction of SBMFT is the emergence of a gapped spin liquid adjacent to the N\'eel phase. As the system enters the spin liquid phase from the N\'eel phase, the spinon condensate vanishes continuously and a gap opens in the spinon spectrum. The transitions between the spin liquid and the other magnetically ordered phases are all first order. The location of the spin-liquid region agrees remarkably well with that reported by Liu \textit{et al.}~\cite{Liu2022DQCP,Liu2024J123} in their tensor network study of the same model, although they found the spin liquid to be gapless.

In mapping out the SBMFT phase diagram, we have also allowed for the possibility of valence-bond crystal (VBC) phases with spontaneously broken lattice translational symmetry. We nevertheless find that none of these VBC phases is stabilized anywhere in the SBMFT phase diagram.     

\subsection{The gapped spin liquid phase and its transition from the Neel ordered phase}

The Néel phase and the gapped spin liquid share the same family of mean-field ansätze. We work in the uniform gauge, in which translational invariance is manifest. Using the notation of Table~\ref{tab:ansatz}, we express the mean-field Hamiltonian as
\begin{equation}\label{eq:zero-flux}
\begin{aligned}
H_{\mathrm{MF}}
={}&\sum_i\Big\{
P\big(\hat A^\dagger_{i,i+\hat x}
+\hat A^\dagger_{i,i+\hat y}\big)\\
&+F_2\big(\hat B_{i,i+\hat x-\hat y}
-\hat B_{i,i+\hat x+\hat y}\big)\\
&-F_3\big(\hat B_{i,i+2\hat x}
+\hat B_{i,i+2\hat y}\big)
+\mathrm{H.c.}\Big\}\\
&+\lambda\sum_{i,\alpha}
b^\dagger_{i,\alpha}b_{i,\alpha}.
\end{aligned}
\end{equation}
After the Fourier transformation, we obtain
\begin{equation}\label{eq:nambu}
H_{\mathrm{MF}}=
\sum_{\mathbf k}\psi_{\mathbf k}^\dagger
\begin{pmatrix}
\varepsilon_{\mathbf k}&\Delta_{\mathbf k}\\
\Delta_{\mathbf k}^*&\varepsilon_{\mathbf k}
\end{pmatrix}
\psi_{\mathbf k}-N\lambda .
\end{equation}
Here \(\psi_{\mathbf k}=(b_{\mathbf k,\uparrow},b^\dagger_{-\mathbf k,\downarrow})^T\) is the Nambu spinor. The normal and anomalous matrix elements are
\begin{equation}\label{eq:matrix-elements}
\begin{aligned}
\varepsilon_{\mathbf k}
&=\lambda+4F_2\delta_{\mathbf k}
-4F_3\eta_{\mathbf k},\\
\Delta_{\mathbf k}
&=4iP\gamma_{\mathbf k},
\end{aligned}
\end{equation}
with
\begin{equation}\label{eq:form-factors}
\begin{aligned}
\delta_{\mathbf k}&=\sin k_x\sin k_y,\\
\eta_{\mathbf k}&=\frac12(\cos 2k_x+\cos 2k_y),\\
\gamma_{\mathbf k}&=\frac12(\sin k_x+\sin k_y).
\end{aligned}
\end{equation}
A bosonic Bogoliubov transformation diagonalizes the Hamiltonian,
\begin{equation}\label{eq:diagonal}
H_{\mathrm{MF}}=
\sum_{\mathbf k,\alpha}
E_{\mathbf k}
\beta^\dagger_{\mathbf k,\alpha}
\beta_{\mathbf k,\alpha}+C,
\end{equation}
where $C$ is an unimportant constant and \(\beta_{\mathbf k,\alpha}\) annihilates a bosonic spinon with dispersion
\begin{equation}\label{eq:dispersion}
E_{\mathbf k}=
\sqrt{\varepsilon_{\mathbf k}^{\,2}
-|\Delta_{\mathbf k}|^2}.
\end{equation}

\begin{figure}[!tp]
\centering
\includegraphics[width=.95\columnwidth]{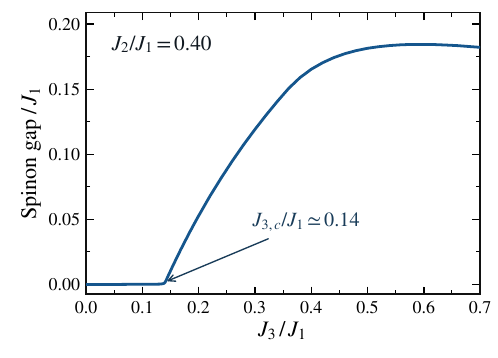}
\caption{
The mean field spinon gap as a function of $J_{3}$ for $J_{2}=0.4J_{1}$.}
\label{fig:gap}
\end{figure}

The spinon dispersion [Eq.~\eqref{eq:dispersion}] attains its minima at \(\mathbf{k}=\pm\mathbf{q}_0\), where \(\mathbf{q}_0=(\pi/2,\pi/2)\). Figure~\ref{fig:gap} shows the evolution of the mean-field spinon gap as a function of \(J_3\) at \(J_2=0.4J_1\), with the variational parameters optimized independently at each value of \(J_3\). In the thermodynamic limit, the spinon gap opens at a critical coupling of \(J_{3c}\simeq 0.14J_1\). For \(J_3<J_{3c}\), the gapless spinons condense at \(\pm\mathbf{q}_0\), giving rise to Néel order with ordering wave vector \(\mathbf{Q}=2\mathbf{q}_0=(\pi,\pi)\). The transition is continuous, with the spinon condensate density vanishing continuously as \(J_3\) approaches \(J_{3c}\) from below and the spinon gap increasing linearly with \(J_3-J_{3c}\) on the spin-liquid side in the vicinity of the transition.

\subsection{The stability of the gapped spin liquid phase with respect to Gaussian gauge fluctuation}
The continuous transition between the N\'eel-ordered phase and the gapped spin liquid phase predicted by SBMFT is in tension with the conventional understanding of gauge fluctuation effects in RVB states. To understand the origin of this tension, we recall that the Schwinger boson representation of the spin operator has an intrinsic local $U(1)$ gauge redundancy~\cite{schwinger}.
More specifically, the physical spin operator is invariant under the following local $U(1)$ gauge transformation,
\begin{equation}\label{eq:gauge-local}
b_{i,\alpha}\rightarrow b_{i,\alpha}e^{i\phi_i},
\end{equation}
where $\phi_i$ is an arbitrary site-dependent gauge phase. The RVB order parameters $\mathcal{A}_{i,j}$ and $\mathcal{B}_{i,j}$, on the other hand, transform nontrivially under such a gauge transformation,
\begin{equation}\label{eq:gauge-bonds}
\begin{aligned}
\mathcal{A}_{i,j}&\rightarrow 
\mathcal{A}_{i,j}e^{i(\phi_i+\phi_j)},\\
\mathcal{B}_{i,j}&\rightarrow 
\mathcal{B}_{i,j}e^{i(\phi_j-\phi_i)}.
\end{aligned}
\end{equation}
The bosonic spinons are thus coupled to an emergent gauge field. To establish the stability of the gapped spin liquid phase, it is therefore necessary to assess the effects of gauge fluctuations in the low-energy effective theory.

Of particular interest here is the observation that the mean-field ansatz of the gapped spin liquid phase [Eq.~\eqref{eq:zero-flux}] is invariant under the following staggered $U(1)$ gauge transformation
\begin{equation}\label{eq:gauge-staggered}
\begin{aligned}
b_{i,\alpha}&\rightarrow b_{i,\alpha}e^{i\phi},
\qquad i\in A,\\
b_{j,\alpha}&\rightarrow b_{j,\alpha}e^{-i\phi},
\qquad j\in B,
\end{aligned}
\end{equation}
where $\phi$ is a site-independent gauge phase. This follows from the fact that $\mathcal{A}_{i,j}$ is nonzero only on bonds connecting different sublattices, while $\mathcal{B}_{i,j}$ is nonzero only on bonds connecting sites within the same sublattice in this ansatz. The invariant gauge group (IGG)~\cite{wangf,wen,yang} of the mean-field ansatz is thus a staggered $U(1)$. This gauge structure is intimately related to the collinear nature of the N\'eel order that emerges upon spinon condensation.

In the conventional Gaussian effective theory, integrating out the gapped bosonic spinons generates a Maxwell action for the staggered $U(1)$ gauge field, which supports a gapless transverse mode in the long-wavelength limit. The compactness of the $U(1)$ gauge field, however, also allows for singular gauge field configurations known as instantons~\cite{polyakov}. According to
a well-known argument~\cite{read,read1,read2}, in $(2+1)$ dimensions, such instantons proliferate when the spinons are fully gapped, resulting in the confinement of spinons. For the spin-$\frac{1}{2}$ antiferromagnet on the square lattice, the nontrivial Berry phases associated with these instantons~\cite{haldane} further lead to spontaneous breaking of lattice symmetries and the development of valence-bond-crystal (VBC) order~\cite{read,read1}. Within this conventional theoretical framework, a fully symmetric gapped spin liquid thus cannot emerge continuously from a collinear N\'eel-ordered phase.

We argue that the above effective field theory argument is inappropriate and that a fully symmetric gapped spin liquid can indeed emerge continuously from a collinear N\'eel-ordered phase. The key point is that fluctuations of the Lagrange multiplier, which enforces the local single-occupancy constraint on the Schwinger bosons, and transforms as the temporal components of an emergent $U(1)$ gauge field, should not be treated at the Gaussian level, as is commonly done in conventional effective theories of RVB states. Instead, the Lagrange multiplier should be integrated out exactly to derive the low-energy effective action for the remaining gauge degrees of freedom. Indeed, in the path-integral formulation of the problem, the local single-occupancy constraint is enforced through destructive interference among contributions from different gauge paths of the Lagrange multiplier. There is thus no a priori reason to expect the path integral over the Lagrange multiplier to be dominated by the vicinity of any particular saddle point. Consequently, a saddle-point approximation followed by a Gaussian expansion about it is generally unjustified for this degree of freedom.

It is important to distinguish the chemical potential introduced in the mean-field Hamiltonian from the Lagrange multiplier that enforces the local single-occupancy constraint in the path-integral formulation. The former enters the mean-field Hamiltonian as a real parameter and controls the total spinon number, whereas the latter enters the Euclidean action through a purely imaginary coupling to the local spinon number. The chemical potential should be understood as a variational parameter specifying the Gaussian ground state, rather than as the saddle-point value of the Lagrange multiplier. The validity of SBMFT as a variational theory of the ground state is logically independent of the validity of the saddle-point approximation for the Lagrange multiplier.

It is instructive to contrast the local single-occupancy constraint considered here with the global particle number constraint in conventional statistical mechanics, in which case the saddle-point approximation to the Lagrange multiplier is justified. The system size provides a natural large parameter that suppresses fluctuations of the Lagrange multiplier around its saddle-point value, which can be identified with the chemical potential in the latter case. The situation is fundamentally different for a local occupancy constraint, in which case the number of independent constraints itself grows extensively with the system size. A local fluctuation of the Lagrange multiplier generally induces only a finite change in the effective action, even in the thermodynamic limit. Consequently, the thermodynamic limit alone provides no justification for a saddle-point approximation for the local Lagrange multiplier.

This distinction bears an interesting analogy to that between global and local $U(1)$ gauge symmetries. While a global $U(1)$ gauge symmetry can be spontaneously broken through the development of the off-diagonal-long-range-order, the spontaneous breaking of a local gauge symmetry is forbidden by Elitzur's theorem~\cite{elitzur}. Replacing the local Lagrange multiplier by a uniform chemical potential, on the other hand, would allow gauge-noninvariant correlation functions to acquire nonzero values, in violation of the local gauge symmetry. This can introduce spurious contributions to the resulting effective action for gauge fluctuations.

A similar reasoning was put forward by one of us in a previous study of the $U(1)$ spin liquid with a large spinon Fermi surface on the triangular lattice~\cite{tri}. In that work, it was shown that integrating out the Lagrange multiplier exactly leads to an effective action for gauge fluctuations that differs qualitatively from that obtained in the conventional Gaussian approximation. In particular, the direct coupling between the transverse gauge field and the spinon current is eliminated by the local occupancy constraint, leaving, to leading order, a coupling between the gauge flux and the scalar spin chirality. Thus, although the phases of the RVB order parameters and the Lagrange multiplier transform as the spatial and temporal components of an emergent $U(1)$ gauge field respectively, the form of the effective action is not dictated by this transformation property alone. In particular, gauge invariance in general implies neither a Maxwell form for the low-energy effective action nor the emergence of Lorentz invariance.

In fact, one of us investigated this issue in detail nearly a decade ago in a study of the same square-lattice $J_1$--$J_2$--$J_3$ model considered here~\cite{li2017}.
We briefly summarize the main arguments of that work below and refer the reader to the original paper for the full derivation. The key observation is that, upon exact integration
over the Lagrange multiplier, the gauge field couples to the spin degrees of freedom only through the gauge fluxes and their corresponding gauge-invariant loop operators. These loop operators describe multispin resonance processes in the RVB state. Among the lowest-order processes are the exchange of singlet partners between two valence bonds on
an elementary square plaquette and fluctuations of the scalar spin chirality on a triangular plaquette. Since the bosonic spinons are fully gapped in the spin liquid phase, the fluctuations of these loop operators are also expected to be gapped. On this basis, it was argued in Ref.~\cite{li2017} that integrating out the spinon degrees of freedom should give rise to a gapped spectrum of gauge flux fluctuations, despite the staggered $U(1)$ gauge symmetry of the underlying mean-field ansatz. Within this picture, the gapped spin liquid phase is expected to be locally stable against Gaussian gauge fluctuations.

\section{Going beyond the SBMFT by Gutzwiller projection}\label{sec:Gutzwiller} 
In SBMFT, the local boson occupancy constraint is enforced only on average. The resulting unphysical fluctuations in the local boson number can lead to a substantial underestimation of the quantum fluctuations of the physical spins. Consequently, SBMFT may fail to capture essential features of the spin correlations in quantum antiferromagnets, calling into question the reliability of the resulting mean-field phase diagram. One might naively expect that the enhanced quantum fluctuations associated with the restoration of the local occupancy constraint would further suppress magnetic order and thereby enlarge the stability region of the gapped spin liquid. However, enhanced quantum fluctuations may also favor spontaneous symmetry breaking in other channels. In particular, various valence-bond crystal (VBC) phases that spontaneously break lattice translation symmetry have been proposed in the literature for the square-lattice \(J_1\)-\(J_2\)-\(J_3\) Heisenberg model~\cite{mambrini,series,Liu2024J123}. 

\subsection{Gutzwiller projected RVB state and its Monte Calro simulation}
To investigate whether the gapped spin liquid can survive the competition with these symmetry-breaking phases, we now go beyond SBMFT and reexamine the variational phase diagram by enforcing the local single-occupancy constraint [Eq.~\eqref{eq:constraint}] through Gutzwiller projection of the mean-field ground states. The Gutzwiller-projected bosonic RVB state, up to a normalization factor is given by 
\begin{equation}\label{eq:projected-state}
|\mathrm{RVB}\rangle=\mathrm{P}_{\mathrm{G}}|\mathrm{G}\rangle=\mathrm{P}_{\mathrm{G}}\left(\sum_{i,j}a(i,j)\hat{A}^{\dagger}_{i,j}\right)^{N/2}|0\rangle
\end{equation}
Here $\mathrm{P}_{\mathrm{G}}$ is the Gutzwiller projection that enforces the occupancy constraint. 

The bosonic RVB ground state can be simulated using the variational Monte Carlo (VMC) sampling in either the orthogonal Ising basis or the nonorthogonal valence bond basis~\cite{boson,liang}. In the Ising basis, we write
\begin{equation}\label{eq:ising-expansion}
|\mathrm{RVB}\rangle=\sum_{R}\psi(R)|R\rangle
\end{equation}
in which $|R\rangle$ denotes an Ising basis vector. $\psi(R)$ is given by a permanent of matrix
\begin{equation}\label{eq:permanent}
\psi(R)=\mathrm{Per}[\mathbf{M}(R)]
\end{equation}
in which $\mathbf{M}(R)$ is an $\frac{N}{2}\times \frac{N}{2}$ matrix with its matrix element given by $M_{k,l}(R)=a(i_{k},j_{l})$. $\{i_{1},\ldots,i_{N/2}\}$ and $\{j_{1},\ldots,j_{N/2}\}$ denote the positions of up-spin and down-spin site. The variational energy of $|\mathrm{RVB}\rangle$ is then given by
\begin{equation}\label{eq:energy-local}
E_{g}=\langle E_{\mathrm{loc}}\rangle=\frac{\sum_{R}|\psi(R)|^{2}E_{\mathrm{loc}}(R)}{\sum_{R}|\psi(R)|^{2}}
\end{equation}
in which the local energy $E_{\mathrm{loc}}(R)$ is given by
\begin{equation}\label{eq:ising-local}
E_{\mathrm{loc}}(R)=\sum_{R'}\langle R|H|R'\rangle\frac{\psi(R')}{\psi(R)}
\end{equation}
To optimize the bosonic RVB state, we also need the gradient of the variational ground-state energy~\cite{umrigar}. For any given real variational parameter $\eta$, we have
\begin{equation}\label{eq:derivative}
\frac{\partial E_{g}}{\partial \eta}=2\mathrm{Re}[\langle \frac{\partial \ln \psi^{*}}{\partial \eta}E_{\mathrm{loc}}\rangle-E_{g}\langle \frac{\partial \ln \psi^{*}}{\partial \eta}\rangle]
\end{equation}

The computation can also be done in the nonorthogonal valence bond basis using the loop gas algorithm~\cite{liang,beach06}. For this purpose, we write
\begin{equation}\label{eq:vb-expansion}
|\mathrm{RVB}\rangle=\sum_{D}\psi_{D}|D\rangle
\end{equation}
where $|D\rangle$ denotes a valence bond configuration,
\begin{equation}\label{eq:vb-config}
|D\rangle=\prod_{ k=1}^{N/2}|(i_{k},j_{k})\rangle
\end{equation}
in which $|(i_{k},j_{k})\rangle$ denotes the spin singlet between site $i_{k}$ and $j_{k}$. $\psi_{D}$ is given by 
\begin{equation}\label{eq:vb-amplitude}
\psi_{D}=\prod_{k=1}^{N/2}a(i_{k},j_{k})
\end{equation}
The expectation value of the Hamiltonian can be expressed in the valence bond basis as
\begin{equation}\label{eq:vb-energy}
\begin{aligned}
E_{g}&=\frac{\sum_{D,D'}W(D,D')E_{\mathrm{loc}}(D,D')}{\sum_{D,D'}W(D,D')}
\end{aligned}
\end{equation}
in which
\begin{equation}\label{eq:vb-weight}
W(D,D')=\psi^{*}_{D}\psi_{D'}\langle D|D'\rangle
\end{equation}
and
\begin{equation}\label{eq:vb-local}
E_{\mathrm{loc}}(D,D')=\frac{\langle D|H|D'\rangle}{\langle D|D'\rangle}
\end{equation}

The gradient of the variational ground-state energy is given by
\begin{equation}\label{eq:loop-gradient}
\frac{\partial E_{g}}{\partial \eta}=2\mathrm{Re}[\langle \frac{\partial \ln \psi^{*}}{\partial \eta}E_{\mathrm{loc}}\rangle-E_{g}\langle \frac{\partial \ln \psi^{*}}{\partial \eta}\rangle]
\end{equation}
where the statistical averages are now taken over pairs of valence bond configurations $D$ and $D'$ with weight $W(D,D')$. In practice, we can also use the RVB amplitude $a(i,j)$ itself as the variational parameter~\cite{sandvik}. The computation of $\frac{\partial \ln \psi}{\partial \eta}$ then becomes extremely simple. More specifically, in the case when the RVB amplitudes $a(i,j)$ are real variables, we have
\begin{equation}\label{eq:multiplicity}
\frac{\partial \ln \psi_{D}}{\partial a(i,j)}=\frac{n_{i,j}(D)}{a(i,j)}
\end{equation}
in which $n_{i,j}(D)$ denotes the number of times that $a(i,j)$ appears in the product of $\psi_{D}$. 

The overlap matrix element $\langle D|D'\rangle$ and the Hamiltonian matrix element $\langle D|H|D'\rangle$ appearing in the above equations [Eqs.~\eqref{eq:vb-weight} and~\eqref{eq:vb-local}] can both be evaluated by forming the transition graph between the two valence bond configurations. The Monte Carlo sampling is then performed in the space of closed loops in the transition graph. A more detailed discussion of such an algorithm can be found in the literature~\cite{liang,beach06,sandvik}.

The Ising and valence-bond basis each have their own advantages and disadvantages. In the Ising basis, the computational cost of evaluating the matrix permanent [Eq.~\eqref{eq:permanent}] grows exponentially with system size. In the valence-bond basis, on the other hand, the sampling weight \(W(D,D')\) is not necessarily nonnegative, rendering the loop-gas algorithm susceptible to the sign problem in frustrated systems. These limitations generally restrict VMC simulations of bosonic RVB states in frustrated quantum antiferromagnets to relatively small systems.
We note, however, that despite the frustration inherent in the \(J_1\)-\(J_2\)-\(J_3\) model, the optimized bosonic RVB states may still be sign-problem-free, allowing simulations of much larger systems. Even in the presence of a sign problem, reliable results can still be obtained by accumulating a sufficiently large number of Monte Carlo samples, provided that the average sign is not prohibitively small.

The variational energy of the bosonic RVB state can also be evaluated using a cluster approximation to the full Gutzwiller projection. To this end, we select a small cluster $C$ containing $N_C$ sites and strictly enforce the single-occupancy constraint within it, leaving the surrounding environment unprojected. Spin correlations within the cluster are then evaluated in the
partially projected ensemble. More specifically, we construct the reduced density operator of the cluster by tracing out the degrees of freedom in $\bar{C}$, the complement of $C$,
\begin{equation}\label{eq:cluster-rho}
\rho_{C}=\mathrm{Tr}_{\bar{C}}
|\mathrm{G}\rangle\langle\mathrm{G}|.
\end{equation}
Since $|\mathrm{G}\rangle$ is a Gaussian state, $\rho_C$ is also Gaussian. It is fully determined by the two-point correlation functions of the bosonic degrees of freedom within $C$~\cite{peschel,peschel09,corneyDrummond2003}, which can be evaluated exactly in $|\mathrm{G}\rangle$. More specifically, we have
\begin{equation}\label{eq:cluster-normal}
\rho_{C}=\frac{1}{\det\mathbf{V}_{C}}
:\exp\left(-\psi^{\dagger}_{C}
\mathbf{V}^{-1}_{C}\psi_{C}\right):,
\end{equation}
where
\begin{equation}\label{eq:cluster-spinor}
\psi^{\dagger}_{C}=
\left(
b^{\dagger}_{1\uparrow},\ldots,
b^{\dagger}_{N_C\uparrow},
b_{1\downarrow},\ldots,b_{N_C\downarrow}
\right)
\end{equation}
denotes the Nambu spinor of the bosonic degrees of freedom within the cluster. The corresponding correlation matrix $\mathbf{V}_{C}$ is given by
\begin{equation}\label{eq:cluster-matrix}
\mathbf{V}_{C}=
\langle\mathrm{G}|\psi_{C}\psi^{\dagger}_{C}|\mathrm{G}\rangle
+\left(
\begin{array}{cc}
0 & 0\\
0 & \mathbf{I}_{N_C}
\end{array}
\right),
\end{equation}
where $\mathbf{I}_{N_C}$ denotes the $N_C\times N_C$ identity matrix.

By virtue of the spin-rotation invariance of the partially projected state, we have $\langle\mathbf{S}_i\cdot\mathbf{S}_j\rangle=3\langle S_i^z S_j^z\rangle$. Thus, to evaluate the variational energy, we need only the diagonal matrix elements of $\rho_C$ in the singly occupied subspace. Let $|R\rangle$ denote an Ising spin configuration in the cluster. Suppose that there are $N^{\uparrow}$ up spins and $N^{\downarrow}=N_C-N^{\uparrow}$ down spins, located at $\{i_1,\ldots,i_{N^{\uparrow}}\}$ and $\{j_1,\ldots,j_{N^{\downarrow}}\}$, respectively. We then have
\begin{equation}\label{eq:cluster-probability}
\langle R|\rho_{C}|R\rangle
\propto\mathrm{Per}[\mathbf{M}(R)],
\end{equation}
where $\mathbf{M}(R)$ is an $N_C\times N_C$ matrix with
elements given by
\begin{equation}\label{eq:cluster-submatrix}
M_{k,k'}(R)=W_{I_k,I_{k'}},
\end{equation}
with
\begin{equation}\label{eq:cluster-index}
I_k=
\begin{cases}
i_k, & k\leq N^{\uparrow},\\
j_{k-N^{\uparrow}}+N_C, & k>N^{\uparrow}.
\end{cases}
\end{equation}
The $2N_C\times 2N_C$ matrix $\mathbf{W}$ is related to
$\mathbf{V}_{C}$ through
\begin{equation}\label{eq:cluster-kernel}
\mathbf{W}=\mathbf{I}_{2N_C}-\mathbf{V}^{-1}_C,
\end{equation}
where $\mathbf{I}_{2N_C}$ denotes the $2N_C\times 2N_C$ identity matrix.

With these diagonal matrix elements [Eq.~\eqref{eq:cluster-probability}], we can evaluate all two-spin correlations within the cluster. The evaluation of the variational energy in the cluster approximation thus reduces to the computation of $2^{N_C}$ permanents of $N_C\times N_C$ matrices. Further details of the cluster approximation to Gutzwiller projection, together with its applications to other systems, will be presented in a forthcoming paper.

\begin{table*}[!tp]
\caption{\label{tab:projected-symmetry}
Spatial symmetries and order parameters for each of the candidate states. Here $C_{ij}=\langle\mathbf S_i\cdot\mathbf S_j\rangle$. $+/-$ means that the corresponding symmetry is preserved/broken. $T_x$ and $T_y$ denote the translation in $x$ and $y$ directions. The mirror lines of $M_h$, $M_v$, and $M_d$ are horizontal, vertical and diagonal, respectively. The wave vector $\mathbf q$ refers to the parent magnetic order, with
$0<q<\pi$ for the spirals. The columnar dimers are assumed horizontal.}
\centering
\small
\setlength{\tabcolsep}{3pt}
\renewcommand{\arraystretch}{1.55}
\begin{tabular*}{\textwidth}{@{\extracolsep{\fill}}lcccccccc@{}}
\hline\hline
Candidate state & $\mathbf q$ & $T_x$ & $T_y$ & $M_h$ & $M_v$ & $M_d$
 & Point group & Spatial order parameters \\
\hline
N\'eel & $(\pi,\pi)$ & $+$ & $+$ & $+$ & $+$ & $+$ & $C_{4v}$
 & $\Phi_1=\Phi_2=D_x=D_y=0$ \\
Spin liquid & --- & $+$ & $+$ & $+$ & $+$ & $+$ & $C_{4v}$
 & $\Phi_1=\Phi_2=D_x=D_y=0$ \\
\hline\noalign{\vskip 4pt}
Stripe & $(\pi,0)$ & $+$ & $+$ & $+$ & $+$ & $-$ & $C_{2v}$
 & $\displaystyle \Phi_1=\frac{1}{N}\sum_i
   \bigl(C_{i,i+\hat x}-C_{i,i+\hat y}\bigr)\ne 0$ \\[7pt]
Axial spiral & $(q,\pi)$ & $+$ & $+$ & $+$ & $+$ & $-$ & $C_{2v}$
 & $\displaystyle \Phi_1=\frac{1}{N}\sum_i
   \bigl(C_{i,i+\hat x}-C_{i,i+\hat y}\bigr)\ne 0$ \\[7pt]
Diagonal spiral & $(q,q)$ & $+$ & $+$ & $-$ & $-$ & $+$ & $C_{2v}$
 & $\displaystyle \Phi_2=\frac{1}{N}\sum_i
   \bigl(C_{i,i+\hat x+\hat y}-C_{i,i+\hat x-\hat y}\bigr)\ne 0$ \\[7pt]
\hline\noalign{\vskip 4pt}
\multicolumn{8}{@{}l}{\textit{Staggered bond order in the VBC states} $\ (\mu=x,y)$}
 & $\displaystyle D_\mu=\frac{1}{2N}\sum_i(-1)^{r_{i,\mu}}
    \bigl(C_{i,i+\hat\mu}-C_{i,i-\hat\mu}\bigr)$ \\[7pt]
\hline
Columnar VBC & --- & $-$ & $+$ & $+$ & $+$ & $-$ & $C_{2v}$
 & $D_x\ne 0,\quad D_y=0$ \\
Plaquette VBC & --- & $-$ & $-$ & $+$ & $+$ & $+$ & $C_{4v}$
 & $|D_x|=|D_y|>0,\quad \Phi_1=0$ \\
Mixed VBC & --- & $-$ & $-$ & $+$ & $+$ & $-$ & $C_{2v}$
 & $D_xD_y\ne 0,\quad (|D_x|\ne |D_y|\ \text{or}\ \Phi_1\ne 0)$ \\
\hline\hline
\end{tabular*}
\par\vspace{5pt}
\begin{minipage}{\textwidth}
\small
\end{minipage}
\end{table*}

\subsection{Gutzwiller-projected phase diagram}
\subsubsection{Phase diagram within the cluster approximation to the full Gutzwiller projection}
\begin{figure}[!tp]
\centering
\includegraphics[width=.88\columnwidth]{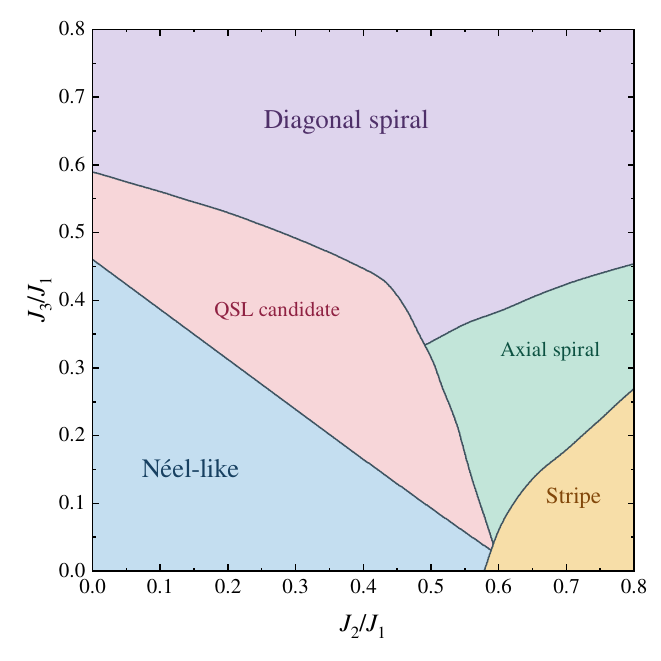}
\caption{
The variational ground-state phase diagrams of the spin-$\frac{1}{2}$ $J_1$--$J_2$--$J_3$ Heisenberg model on the square lattice obtained within the cluster approximation to Gutzwiller projection. The cluster approximation is implemented using a $3\times 3$ cluster embedded in a $48\times 48$ lattice with periodic boundary conditions. }
\label{fig:projected-cluster}
\end{figure}

We start with the result of the cluster approximation. The ground-state phase diagram of the spin-$\frac{1}{2}$ $J_1$--$J_2$--$J_3$ Heisenberg model obtained within the cluster approximation to Gutzwiller projection is shown in Fig.~\ref{fig:projected-cluster}. The underlying mean-field states are defined on a $48\times48$ lattice with periodic boundary conditions. We employ a $3\times3$ cluster for the partial Gutzwiller projection, as it naturally accommodates all three types of exchange bonds in the $J_1$--$J_2$--$J_3$ model.

The overall structure of the resulting phase diagram is remarkably similar to that predicted by SBMFT [Fig.~\panelref{phase}{mean-field}]. As in SBMFT, we find that the gapped spin liquid emerges continuously from the N\'eel-ordered phase. A closer inspection, however, reveals that the region of stability of the gapped spin liquid is enlarged primarily at the expense of the diagonal spiral phase. In particular, in contrast to the prediction of SBMFT, the gapped spin liquid now occupies a finite interval of $J_3/J_1$ even along the $J_2=0$ line, separating the N\'eel-ordered phase from the diagonal spiral phase. The existence of a spin liquid phase adjacent to the N\'eel-ordered phase at $J_2=0$~\cite{j3ed} is consistent with the findings of Liu \textit{et al.}~\cite{Liu2024J123} in their tensor network study of the same model, although they claim the spin liquid to be gapless.

\subsubsection{Phase diagram with full Gutzwiller projection}
We now turn to the variational phase diagram obtained with full Gutzwiller projection. Since the computational cost of evaluating a matrix permanent grows exponentially with system size, we restrict our Monte Carlo simulations in the Ising basis to a $6\times6$ lattice. The loop gas algorithm in the valence bond basis allows us to study larger systems. However, in the strongly frustrated regime, the negative sign problem still severely limits the accessible system size. We therefore perform loop gas simulations on $6\times6$ and $8\times8$ lattices. We have verified that the two approaches yield consistent results on the $6\times6$ lattice.

In our calculations, we adopt two different parametrizations of the variational RVB state. In the first, we optimize the parameters of the underlying mean-field ansatz, while in the second, we directly optimize the RVB amplitudes $a(i,j)$. For commensurate phases, such as the N\'eel-ordered and stripe-ordered phases, the two approaches yield nearly identical
results. For both the axial and diagonal spiral phases, however, the generally incommensurate ordering wave vector favored by the exchange couplings is incompatible with the periodic boundary conditions on these small lattices. Under such circumstances, the mean-field parametrization proves too restrictive to adequately describe the resulting incommensurate spin correlations. The unrestricted optimization of the RVB amplitudes, on the other hand, provides sufficient flexibility to capture the evolution of the spin correlation pattern as the exchange couplings are varied. An additional advantage of directly optimizing the RVB amplitudes is that the variational RVB state can naturally accommodate valence-bond crystal (VBC) phases with spontaneously broken translational symmetry. Since neither the size of the unit cell nor the pattern of translational symmetry breaking is prescribed a priori, this approach allows for a less biased investigation of competing VBC orders.

\begin{figure*}[!tp]
\centering
\begin{minipage}[t]{.44\textwidth}
\panelhead{projected6}{}
\includegraphics[width=\linewidth]{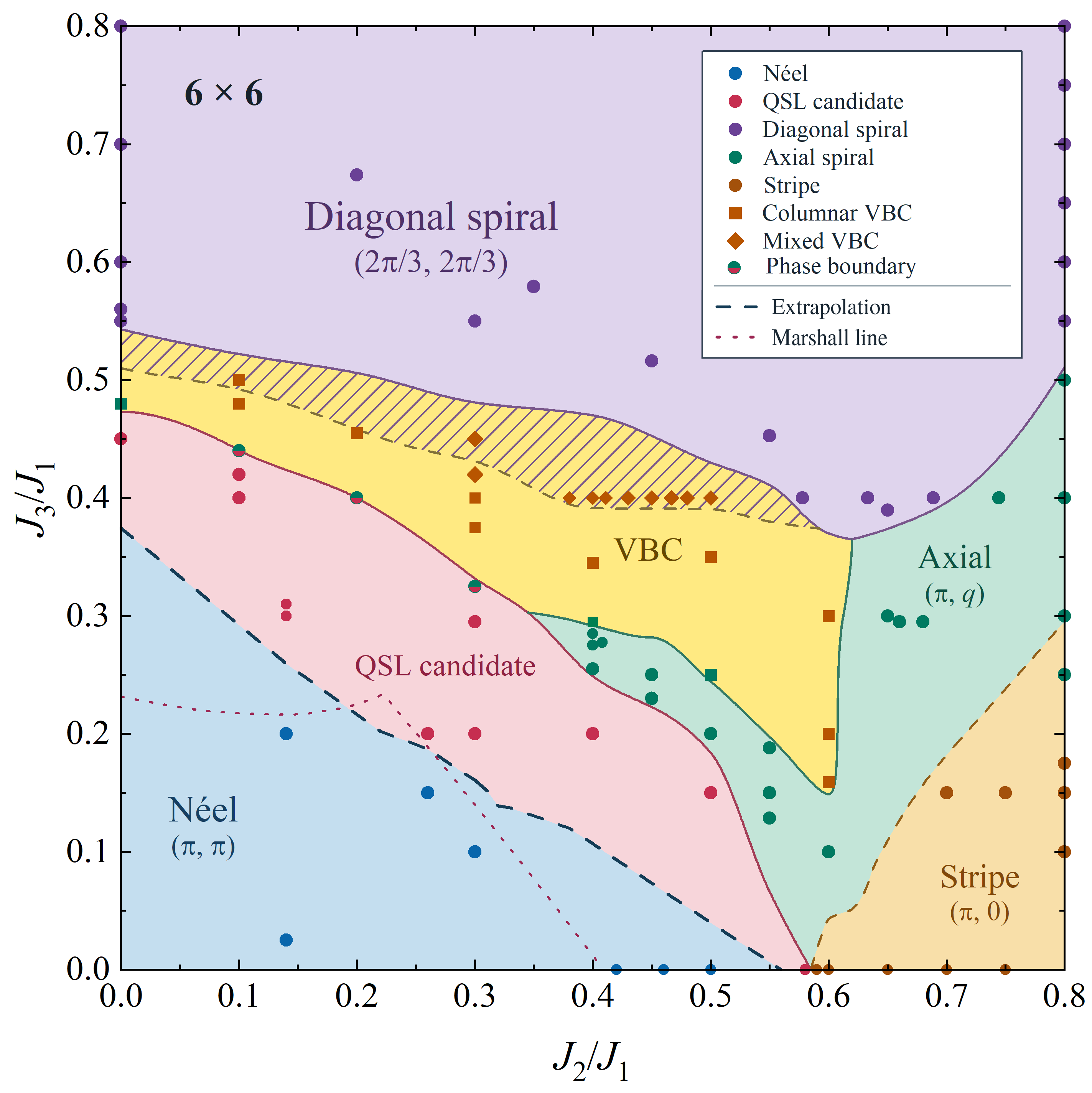}
\end{minipage}\hspace{.028\textwidth}%
\begin{minipage}[t]{.44\textwidth}
\panelhead{projected8}{}
\includegraphics[width=\linewidth]{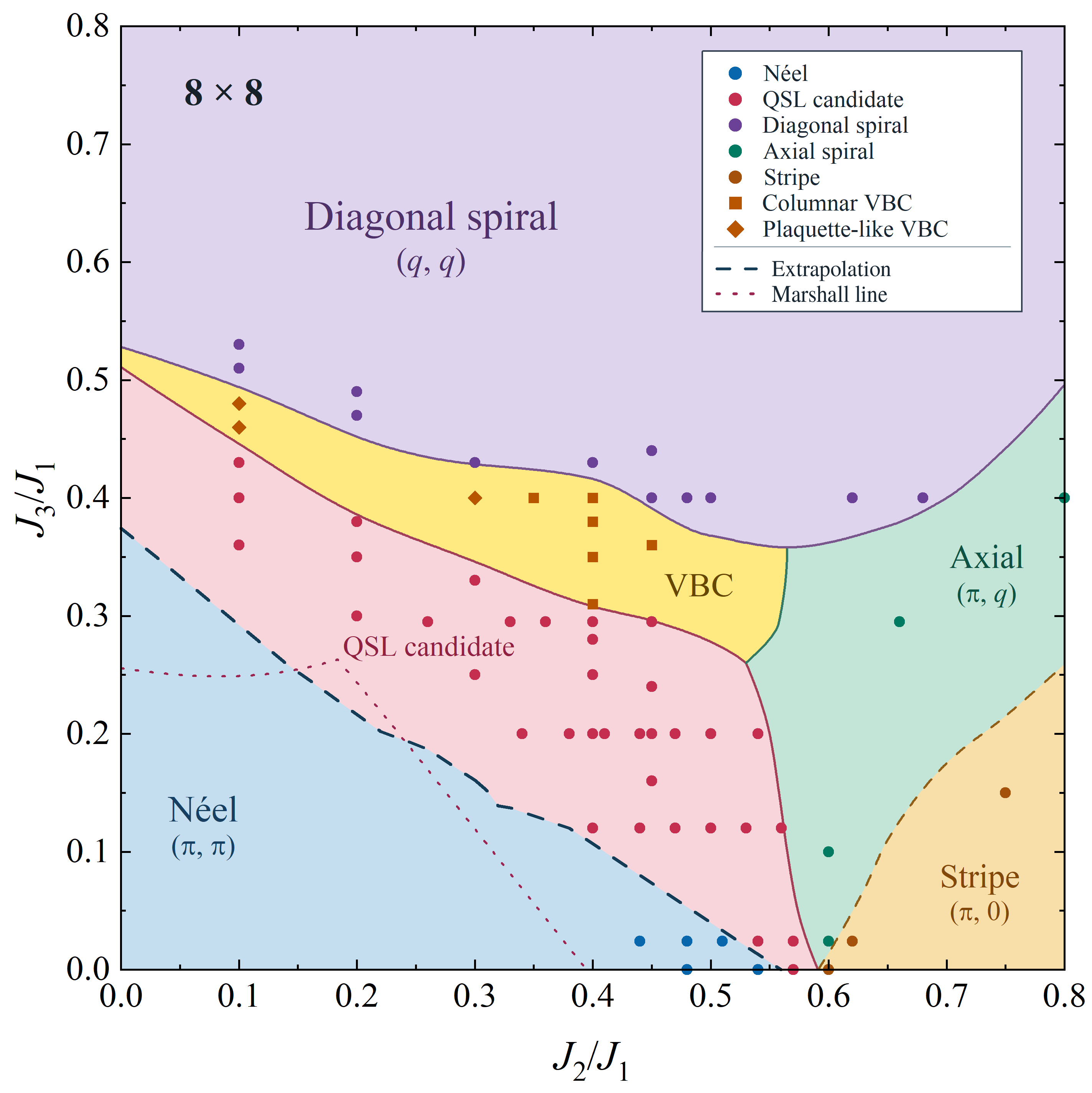}
\end{minipage}\par
\vspace{3pt}
\begin{minipage}{.908\textwidth}
\panelhead{patterns}{}
\centering
\begin{minipage}{.63\linewidth}
\centering
\includegraphics[width=.8556\linewidth]{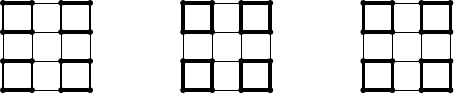}\par
\smallskip
\small
\makebox[.32\linewidth]{Columnar}%
\makebox[.36\linewidth]{Plaquette}%
\makebox[.32\linewidth]{Mixed}\par
\end{minipage}
\end{minipage}
\caption{
Variational ground-state phase diagrams of the spin-$\frac{1}{2}$ $J_1$--$J_2$--$J_3$ Heisenberg model on the square lattice obtained with full Gutzwiller projection on \panletter{projected6} $6\times6$ and \panletter{projected8} $8\times8$ lattices. The symbols indicate the points in parameter space at which the variational optimization has been attempted. Solid lines separate regions with distinct
spatial symmetries of the spin correlations. Dashed lines separate regions sharing the same spatial symmetries and are determined by extrapolation procedure described in the main text. The dotted line in the lower-left corner of each panel marks the onset of sign changes in the RVB amplitudes. Here the bonds are always oriented from sublattice $A$ to sublattice $B$.
The first RVB amplitude to change sign is $a(2,1)$ upon crossing the right-hand branch of this line and $a(3,0)$ upon crossing its upper branch. The hatched region within the valence-bond crystal (VBC) phase in \panletter{projected6} denotes a coexistence region of VBC order and diagonal spiral correlations, in which the spin correlations break both translational symmetry and the two mirror symmetries $M_h$ and $M_v$. \panletter{patterns} Patterns of translational symmetry breaking in the columnar, plaquette, and mixed columnar--plaquette VBC states, from left to right.}
\label{fig:projected-full}
\end{figure*}

The small size of the simulated lattices makes it difficult to distinguish an intrinsic spin gap from a finite-size gap. We therefore rely on differences in the spatial symmetries of the spin correlations $C_{ij}=\langle\mathbf S_i\cdot\mathbf S_j\rangle$ to identify boundaries between symmetry-distinct regions of the phase diagram. Whether a given phase exhibits long-range magnetic order in the thermodynamic limit will be addressed separately below. Table~\ref{tab:projected-symmetry} summarizes the patterns of spatial symmetry breaking in the various candidate states and defines the corresponding order parameters used in our numerical calculations.

Figures~\panelref{projected-full}{projected6} and~\panelref{projected-full}{projected8} show the variational ground-state phase diagrams obtained with full Gutzwiller projection on the $6\times6$ and $8\times8$ lattices, respectively. The solid lines separate phases with distinct spatial symmetries of the spin correlations. We note, however, that the spin correlations in the N\'eel-ordered phase and the gapped spin liquid phase share the same spatial symmetries, as do those in the stripe-ordered and axial spiral phases. The corresponding phase
boundaries, indicated by dashed lines, are determined by finite-size scaling and extrapolation of the respective magnetic order parameters, as discussed below.

In addition to the four families of states motivated by the semiclassical analysis, all of which exhibit translationally invariant spin correlations, our
unrestricted optimization of the RVB amplitudes reveals three distinct types of VBC order, namely, columnar, plaquette, and mixed columnar--plaquette order. Remarkably, although no particular unit cell is imposed a priori, the spin correlation patterns of all three VBC states can be accommodated within a $2\times2$ unit cell. The corresponding patterns of translational
symmetry breaking are illustrated in Fig.~\panelref{projected-full}{patterns}. Liu \textit{et al.}~\cite{Liu2022DQCP,Liu2024J123} also reported both plaquette and mixed columnar--plaquette VBC order in their tensor network study of the same model. 

On both lattices [Figs.~\panelref{projected-full}{projected6} and~\panelref{projected-full}{projected8}], the VBC region lies predominantly between the quantum spin liquid and the diagonal spiral phases. Despite the qualitative similarity in its overall shape and location, both the extent of the VBC region and the relative stability of the different VBC patterns exhibit an appreciable size dependence. More specifically, the VBC region is considerably broader on the $6\times6$ lattice than on the $8\times8$ lattice. On the $6\times6$ lattice, we also find a region in which VBC order coexists with spin correlations characteristic of the diagonal spiral phase. No such overlap is observed on the $8\times8$ lattice. Furthermore, while columnar and mixed columnar-plaquette VBC orders dominate on the $6\times6$ lattice, columnar and pure plaquette VBC orders prevail on the $8\times8$ lattice.

As discussed above, the spin correlations in the N\'eel-ordered phase and the gapped spin liquid phase share the same spatial symmetries. The symmetry-based diagnostics are therefore insufficient to distinguish between these two phases. To locate the phase boundary, we need to examine the long-range behavior of the spin correlations. Fortunately, the loop gas simulation of the Gutzwiller-projected RVB state is free from the negative sign problem throughout most of the N\'eel-ordered region, allowing us to study much larger systems.

To understand the origin of this property, we recall that the N\'eel-ordered phase and the gapped spin liquid phase share the same family of mean-field ans\"atze, which gives rise to bipartite RVB amplitudes. More specifically, in the uniform gauge, the RVB amplitude is given by
\begin{equation}\label{eq:rvb-amplitude}
a(\mathbf{r}_i-\mathbf{r}_j)
=-\frac{1}{2N}\sum_{\mathbf{k}}
\frac{\Delta_{\mathbf{k}}}
{\varepsilon_{\mathbf{k}}+E_{\mathbf{k}}}
e^{i\mathbf{k}\cdot(\mathbf{r}_i-\mathbf{r}_j)}.
\end{equation}
Since $\varepsilon_{\mathbf{k}+\mathbf{Q}}=\varepsilon_{\mathbf{k}}$ and $\Delta_{\mathbf{k}+\mathbf{Q}}=-\Delta_{\mathbf{k}}$ [Eqs.~\eqref{eq:matrix-elements} and~\eqref{eq:form-factors}], where $\mathbf{Q}=(\pi,\pi)$, the contributions from $\mathbf{k}$ and $\mathbf{k}+\mathbf{Q}$ cancel exactly whenever sites $i$ and $j$ belong to the same sublattice. The RVB amplitude [Eq.~\eqref{eq:rvb-amplitude}] thus vanishes identically between sites on the same sublattice. If, in addition, a gauge can be chosen in which the RVB amplitudes are nonnegative on all bonds oriented from sublattice $A$ to sublattice $B$, the Gutzwiller-projected RVB state satisfies the Marshall sign rule in the Ising basis~\cite{marshall,boson}. The same condition guarantees that the Monte Carlo sampling weight $W(D,D')$ in the loop gas representation is nonnegative
for any pair of valence-bond configurations $D$ and $D'$. We find that this condition is indeed satisfied throughout most of the N\'eel-ordered region (see the lower-left region
bounded by the red dotted line and the coordinate axes in each of Figs.~\panelref{projected-full}{projected6} and~\panelref{projected-full}{projected8}).

We can thus determine the phase boundary between the N\'eel-ordered phase and the spin liquid phase through a finite-size scaling analysis of the static spin structure factor at $\mathbf{Q}=(\pi,\pi)$. More specifically, the squared staggered magnetization in the thermodynamic limit is given by
\begin{equation}\label{eq:staggered-magnetization}
m_s^2(\infty)=\lim_{N\rightarrow\infty}\frac{S(\mathbf{Q})}{N},
\end{equation}
where
\begin{equation}\label{eq:structure-factor}
S(\mathbf{q})=\frac{1}{N}\sum_{i,j}
e^{i\mathbf{q}\cdot(\mathbf{r}_i-\mathbf{r}_j)}
\langle\mathbf{S}_i\cdot\mathbf{S}_j\rangle
\end{equation}
is the static spin structure factor. We estimate the phase boundary by extrapolating $m_s^2(\infty)$ to zero as we approach the spin liquid phase from the N\'eel-ordered side.

\begin{figure*}[!tp]
\centering
\begin{minipage}[t]{.49\textwidth}
\panelhead{scaling}{}
\includegraphics[width=\linewidth]{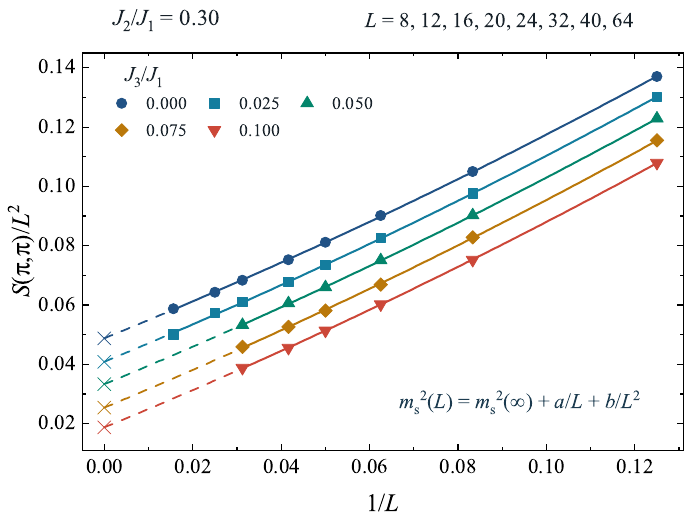}
\end{minipage}\hfill
\begin{minipage}[t]{.49\textwidth}
\panelhead{zero}{}
\includegraphics[width=\linewidth]{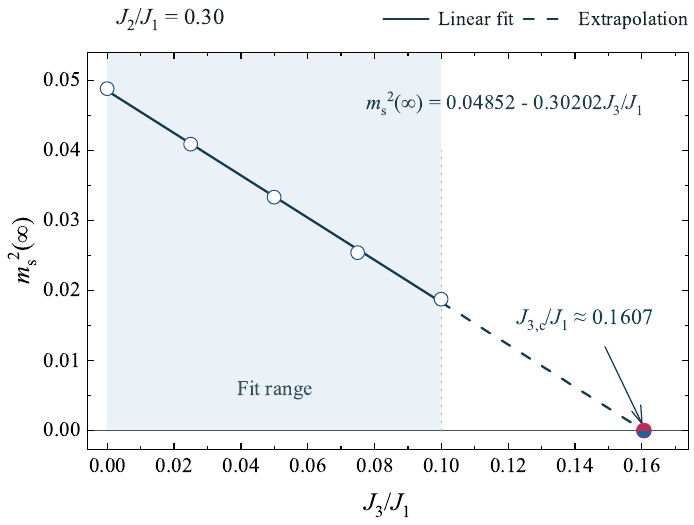}
\end{minipage}
\caption{
Finite-size scaling and extrapolation of the squared staggered magnetization obtained from loop gas simulations of the fully Gutzwiller-projected RVB state at $J_2=0.3J_1$.
\panletter{scaling} Finite-size scaling of $m_s^2(L)=S(\pi,\pi)/L^2$ [Eq.~\eqref{eq:scaling}] for different values of $J_3$ on lattices with linear dimensions up to $L=64$. The crosses indicate the extrapolated values
in the thermodynamic limit. \panletter{zero} Evolution of $m_s^2(\infty)$ with $J_3/J_1$. The solid line represents a linear fit to the numerical data in the shaded region. The dashed line denotes its extrapolation to $m_s^2(\infty)=0$, yielding an estimated critical coupling of $J_{3,c}/J_1\simeq 0.1607$.}
\label{fig:finite-size}
\end{figure*}

This procedure [Eqs.~\eqref{eq:staggered-magnetization} and~\eqref{eq:structure-factor}] is illustrated in Fig.~\ref{fig:finite-size} for $J_2=0.3J_1$. As shown in Fig.~\panelref{finite-size}{scaling}, the finite-size dependence of the squared staggered magnetization is well described by the scaling form~\cite{sandvik97}
\begin{equation}\label{eq:scaling}
m_s^2(L)=m_s^2(\infty)+\frac{a}{L}+\frac{b}{L^2},
\end{equation}
where $L$ is the linear dimension of the lattice and $m_s^2(L)=S(\mathbf{Q})/L^2$. Interestingly, we find that $m_s^2(\infty)$ decreases almost linearly with increasing $J_3$ over the range of exchange couplings accessible to our large-scale loop gas simulations. A linear extrapolation of $m_s^2(\infty)$ to zero yields an estimate of $J_{3,c}\simeq 0.16J_1$ for the critical coupling, as shown in Fig.~\panelref{finite-size}{zero}. The dashed line separating the N\'eel-ordered phase from the gapped spin liquid phase in Fig.~\ref{fig:projected-full} is determined using this procedure.

Similarly, the stripe and axial spiral states cannot be distinguished on the basis of the spatial symmetries of their spin correlations alone. Fortunately, with a suitable redefinition of the two sublattices, the loop gas simulation is also free from the negative sign problem throughout most of the stripe-ordered region. For the stripe state with ordering wave vector $\mathbf{Q}=(\pi,0)$, the two sublattices are defined by the parity of the $x$ coordinate. We can thus determine the boundary of the stripe-ordered phase by following the same finite-size scaling and extrapolation procedure for the static spin structure factor at $\mathbf{Q}=(\pi,0)$.

For the noncollinear states, including both the axial and diagonal spiral states, however, the severe negative sign problem precludes a similar finite-size scaling analysis. It thus remains unclear whether the regions labeled as axial and diagonal spiral phases in the variational phase diagram exhibit long-range magnetic order or host nematic spin liquid phases with incommensurate spin correlations. We leave the resolution of this challenging issue to future studies.

\section{Comparison of the phase diagrams obtained at different levels of approximation}\label{sec:comparison}

In this work, we have investigated the ground-state phase diagram of the spin-$\frac{1}{2}$ $J_1$--$J_2$--$J_3$ Heisenberg model on the square lattice using four different theoretical approaches, all of which can be understood from a common variational perspective. The semiclassical approximation amounts to approximating the ground state by a direct product of local spin coherent states and thus neglects quantum entanglement entirely. The remaining three approaches incorporate quantum entanglement at different levels. In SBMFT, the ground state is approximated by a Gaussian state of Schwinger bosons, with the local single-occupancy constraint enforced only on average. The effects of the local occupancy constraint are subsequently incorporated through Gutzwiller projection, either approximately within a finite cluster or exactly over the entire lattice.

It is instructive to compare the phase diagrams obtained within these four approaches (Figs.~\ref{fig:phase}, \ref{fig:projected-cluster}, and~\ref{fig:projected-full}). Despite the substantial differences in the treatment of quantum fluctuations, the four magnetic ordering patterns identified in the semiclassical analysis remain essential to understanding the overall structure of the quantum phase diagram. The most
striking effect of quantum fluctuations is the emergence of an extended spin liquid region adjacent to the N\'eel-ordered phase. This salient feature of the SBMFT phase diagram survives Gutzwiller projection. In particular, both the cluster approximation and the full Gutzwiller projection predict a finite window of the spin liquid phase along the $J_2=0$ line, where SBMFT predicts a direct transition between the N\'eel-ordered and diagonal spiral phases.

An important new feature revealed by the full Gutzwiller projection is the emergence of VBC order along a substantial portion of the boundary between the spin liquid and the diagonal
spiral phase. The development of VBC order reduces, but does not eliminate, the region of stability of the spin liquid. Remarkably, even when the RVB amplitudes are optimized without imposing any particular spatial symmetry, the spin liquid remains stable against competing VBC orders over an extended region of the phase diagram. The calculations with full Gutzwiller projection, however, suffer from considerable finite-size effects in the strongly frustrated regime, where the negative sign problem precludes large-scale simulations. Indeed, both the extent of the VBC region and the relative stability of the different VBC patterns exhibit an appreciable size dependence. A reliable determination of the phase boundaries in this regime will therefore require further investigation. Nevertheless, the persistence of an extended spin liquid region adjacent to the N\'eel-ordered phase in all three quantum treatments lends support to the possibility that a fully symmetric spin liquid can emerge directly from a collinear N\'eel-ordered phase.

\section{Conclusions and Discussions}\label{sec:conclusion} 
In this work, we have investigated the ground-state phase diagram of the spin-$\frac{1}{2}$ $J_1$--$J_2$--$J_3$ Heisenberg model on the square lattice within the framework of bosonic RVB theory. We have employed both the Schwinger boson mean-field ground state and its Gutzwiller-projected counterpart as variational wave functions for the ground state of the model. Both approaches predict an extended spin liquid region adjacent to the N\'eel-ordered phase. The location of this region in the phase diagram agrees remarkably well with that reported by Liu \textit{et al.}~\cite{Liu2022DQCP,Liu2024J123} in their tensor network study of the same model, although they identified the spin liquid as gapless. A particularly interesting implication of our results
is that a fully symmetric gapped spin liquid can emerge continuously from a collinear N\'eel-ordered phase.

We believe that the bosonic RVB theory provides a more natural description of such a gapped spin liquid and its transition to the collinear N\'eel-ordered phase than does its fermionic counterpart. In particular, both phases can be described within the same family of ansatze in the bosonic formulation, with the transition between them driven by the continuous disappearance of the spinon condensate. We expect this scenario to be relevant to a broad class of spin liquid candidates in the vicinity of a magnetic ordering instability, where the spin correlation length on the spin liquid side becomes much larger than the lattice spacing and the pattern of short-range spin correlations remains nearly unchanged across the transition.

We further argue that the spectrum of gauge flux fluctuations can be fully gapped despite the staggered $U(1)$ gauge symmetry of the underlying mean-field ansatz. Within this picture, the spin liquid is locally stable against Gaussian gauge fluctuations and may possess $Z_2$ topological order.

This scenario stands in sharp contrast to the predictions of conventional effective gauge theories, in which fluctuations of the Lagrange multiplier are treated at the Gaussian level. Within these theories, instantons are expected to proliferate once the spinons are fully gapped, leading to spontaneous breaking of lattice symmetries and the development of VBC order.
Our analysis highlights once again the importance of enforcing the local single-occupancy constraint on the Schwinger bosons \emph{exactly} before performing a Gaussian expansion in the remaining gauge degrees of freedom. The gauge symmetry of the mean-field ansatz alone is insufficient to determine either the low-energy dynamics of the emergent gauge field or the topological nature of the resulting spin liquid.

The methods developed in this work can be readily extended to the study of other strongly frustrated quantum antiferromagnets. In particular, the semiclassical analysis of a given model
provides a systematic approach to constructing Schwinger boson mean-field ansatze for the competing quantum phases in the system. The cluster approximation to Gutzwiller projection, on the other hand, offers an efficient means of assessing their relative stability. The insights gained from our analysis of gauge fluctuations may also have broader implications for the stability of quantum spin liquids in such systems.

\begingroup\widowpenalty=10000 A natural next step would be to investigate how further-neighbor exchange interactions affect the stability and nature of spin liquid phases in Heisenberg antiferromagnets on the triangular and kagome lattices. Of particular interest is whether the mechanism proposed in this work for the continuous emergence of a gapped spin liquid from a collinear N\'eel-ordered phase
can also operate in systems with noncollinear magnetic order.\par\endgroup

\begin{acknowledgments}
We acknowledge the support from the National Natural Science Foundation of China (Grant No.~12274457). We acknowledge the use of AI tools to assist with code debugging, test calculations on small systems, and literature searches. We take full responsibility for the content, results, and conclusions of this manuscript.
\end{acknowledgments}\par\vspace{0pt plus 1fil}

\end{document}